\documentclass[twoside,a4paper,11pt]{sea10}
\usepackage{setspace}
\usepackage{graphicx}
\usepackage{hyperref}
\usepackage{media9}
\usepackage[dvipsnames]{xcolor}
\usepackage{natbib}
\bibpunct{(}{)}{;}{a}{}{,}
\usepackage{amsmath,amssymb}
\begin{document}
\pagenumbering{arabic}
\pagestyle{myheadings}
\thispagestyle{empty}
{\flushleft\includegraphics[width=\textwidth,bb=58 650 590 680]{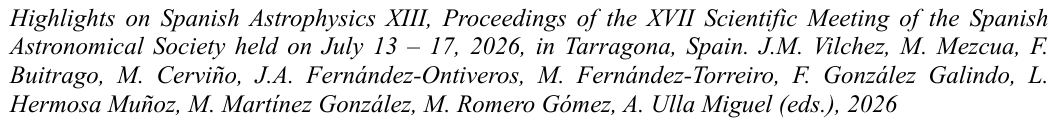}}
\vspace*{-1.2cm}
\begin{flushleft}
{\bf {\LARGE
%
Updated {\tt StarHorse} results for {\it Gaia} DR3 stars: \\ Sharper maps of the inner Milky Way and beyond
%
}\\
\vspace*{1cm}
%
A. Khalatyan$^{1}$,
F. Anders$^{2,3,4}$,
C. Chiappini$^{1}$,\\
A. B.~A. Queiroz$^{5,6}$,
S. Nepal$^{7}$, and 
G. Limberg$^{8}$
%
}\\
\vspace*{0.5cm}
%
{\footnotesize
$^{1}$
Leibniz-Institut f\"ur Astrophysik Potsdam (AIP), An der Sternwarte 16, 14482 Potsdam, Germany\\
$^{2}$
Departament de F\'isica Qu\`antica i Astrof\'isica (FQA), Universitat de Barcelona (UB), Mart\'i i Franqu\`es 1, E-08028 Barcelona, Spain; \, correspondence: {\tt \href{mailto:fanders@fqa.ub.de}{fanders@fqa.ub.de}}\\
$^{3}$
Institut de Ci\`encies del Cosmos (ICCUB), Universitat de Barcelona (UB), Mart\'i i Franqu\`es 1, E-08028 Barcelona, Spain\\
$^{4}$
Institut d'Estudis Espacials de Catalunya (IEEC), Esteve Terradas 1, Edifici RDIT, Campus PMT-UPC, 08860 Castelldefels (Barcelona), Spain\\
$^{5}$
Instituto de Astrof\'isica de Canarias, E-38200 La Laguna, Tenerife, Spain\\
$^{6}$
Departamento de Astrof\'isica, Universidad de La Laguna,           E-38205 La Laguna, Tenerife, Spain\\
$^{7}$
Sydney Institute for Astronomy, School of Physics, University of Sydney, NSW 2006, Australia\\
$^{8}$
Kavli Institute for Cosmological Physics, Department of Astronomy \& Astrophysics, University of Chicago, Chicago, IL 60637, USA
}
%
\end{flushleft}
%
\markboth{
Updated {\tt StarHorse} results for {\it Gaia} DR3
}{ 
%
Khalatyan, Anders, Chiappini, et al. 
%
}
\thispagestyle{empty}
\vspace*{0.4cm}
\begin{minipage}[l]{0.09\textwidth}
\ 
\end{minipage}
\begin{minipage}[r]{0.9\textwidth}
\section*{Abstract}{\small
%
Precise and accurate inference of stellar parameters (such as mass, age, metallicity), distances, and extinctions continues to be a bottleneck for Galactic archaeology with big data. In a series of previous papers, we have developed \texttt{StarHorse}, a Bayesian inference framework to infer the joint posterior for stars in the Local Group, given a set of spectro-photo-astrometric observations.
We improve our \texttt{StarHorse} pipeline for \textit{Gaia} DR3, delivering homogeneous stellar parameters, distances, and extinctions down to $G = 18.5$ for over 375 million sources with improved calibrations. We also improve our treatment of the input parallax data, following the considerations of \citet{Weiler2025}.
The \texttt{StarHorse} Bayesian framework is applied to \textit{Gaia} DR3 astrometry, BP/RP photometry, and stellar parameters derived from \textit{Gaia} DR3 BP/RP spectra when available.
We provide $T_{\rm eff}$, $\log g$, [M/H], distances, and extinctions for 375 million stars (204M with XP spectra, 171M without).
This updated \texttt{StarHorse} \textit{Gaia} DR3 catalogue is now publicly available and provides a roadmap for future exploitations of {\it Gaia} DR4.

%
\normalsize}
\end{minipage}
%
%

\section{Introduction}

Stellar distances and astrophysical parameters are the fundamental observables for Galactic archaeology. Distances convert positions on the sky into a three-dimensional map of our Milky Way, while stellar parameters such as effective temperature, surface gravity, luminosity, chemical abundances, and age provide the physical and chemical context needed to interpret the maps. Together, these quantities allow us to trace the formation, evolution, and assembly history of the Galaxy.

\texttt{StarHorse} \citep{Queiroz2018} was developed as a versatile probabilistic tool for determining reliable astrophysical parameters, distances, and extinctions for large numbers of stars. By combining astrometric, photometric, spectroscopic, and radial-velocity information in a Bayesian framework, \texttt{StarHorse} jointly infers the fundamental stellar parameters age, mass, metallicity, as well as distance, and extinction. This approach is particularly well suited to the demands of large-scale Galactic surveys, in which heterogeneous data sources are unavoidable. In the past, we have used \texttt{StarHorse}  both in the context of spectroscopic stellar surveys \citep{Anders2018, Queiroz2018, Queiroz2020, Queiroz2023, Nepal2024} and without spectroscopic data, using {\it Gaia} combined with mid-infrared photometric data \citep{Anders2019, Anders2022}, for large-scale studies of Galactic structure and evolution.

\textit{Gaia} \citep{GaiaCollaboration2016} has become our principal tool for resolving the history of the Galaxy in both space and time \citep{Brown2021, Brown2026}, transforming our view of the Milky Way from a blurred, qualitative picture of a Galactic disc into a six-dimensional phase-space structure that starts to be resolvable as a function of age. Its instruments have measured the positions, parallaxes, three-dimensional motions, and colours of nearly two billion stars with unprecedented accuracy. 

One of the major novelties of \textit{Gaia} Data Release 3 \citep{GaiaCollaboration2023} lied in the publication of the low-resolution ($R\sim50$) XP spectra \citep{Carrasco2021, DeAngeli2023}, which significantly helped in constraining stellar atmospheric parameters and interstellar extinction \citep{DeAngeli2023, Fouesneau2023}. 
Many works have exploited this new spectroscopic dimension for different science cases using a wealth of machine-learning approaches \citep[e.g.][]{Witten2022, Lucey2023, Sanders2023, Perez-Couto2024, Yao2024, Kane2025, Nizovkina2025}. For example, in \citet{Khalatyan2024} we provided new stellar parameter estimates for stars with \textit{Gaia} DR3 spectra using extreme gradient-boosted trees and a multi-survey spectroscopic training dataset. Nevertheless, in that paper we did not publish new stellar distances, since our machine-learning approach did not yield improvements over our previous results in this case.

The need for a rigorous statistical treatment of the problem of computing stellar distances (see \citealt{Luri2018}) has recently been renewed by \citet{Weiler2025}. This author showed that most of the parallactic distance estimates published over the past decades suffer from a misconception carried on since the paper of \citet{Lutz1973}, which results in a wrong $\propto d^2$ term often used in the prior (e.g. \citealt{Binney2014, Bailer-Jones2015, Santiago2016, Queiroz2018}). 
In the context of Galactic cartography, small systematic errors in distance can already translate into the detection of spurious structures or biased interpretations of population boundaries. 

In this paper, we build upon our previous efforts to provide stellar parameters based on {\it Gaia} DR3, namely the photo-astrometric Bayesian inference carried out in \citet{Anders2022} and the ML improvements for stars with XP spectra reported in \citet{Khalatyan2024}. We publish the results of a new \texttt{StarHorse} run on \textit{Gaia} DR3 that delivers improved distances, extinctions,
and stellar parameters down to $G\simeq18.5$\,mag for about 375 million stars. 

\section{The new {\tt StarHorse} DR3 run}\label{sec:newrun}
\vspace*{-0.4cm}

This section presents the details of our \texttt{StarHorse} rerun on \textit{Gaia} DR3 data, including a summary of how the code works, recent modifications in terms of distance and extinction priors, and how we incorporate data derived from {\it Gaia} XP spectra. 


\texttt{StarHorse} \citep{Queiroz2018} is a Bayesian inference framework that computes the joint posterior of stellar parameters --- mass, age, metallicity [M/H], distance, and extinction $A_V$ --- given a set of spectro-photometric observations. The parameter space is sampled on a grid of PARSEC1.2S+COLIBRI evolutionary models \citep{Bressan2012} covering a wide range of masses, ages, and metallicities. For each star, the likelihood combines the observed magnitudes, parallaxes, and (when
available) spectroscopic or XP-spectra-derived atmospheric parameters with their respective Gaussian uncertainties; priors on the age and metallicity distributions, as well as geometric density distributions for each of the major Galactic stellar components follow the prescription of \citet{Queiroz2023}. The output for each source includes the median and the 16th and 84th percentiles ($q_{16}, q_{84}$) of every marginalised posterior.

\vspace*{-0.6cm}

\subsection{Incorporating the \citet{Weiler2025} corrections in the parallax treatment}
\vspace*{-0.3cm}


Computing distances $d$ from observed parallaxes $\varpi$ is not a trivial calculation, as outlined by e.g. \citet{Luri2018} -- in particular, low signal-to-noise ratio parallax measurements can produce negative observed parallaxes. The recent theoretical work by \citet{Weiler2025} revisited this inversion problem 
and demonstrated that a significant part of the literature of the past decades was plagued by two conceptional errors (1. a wrong $\propto d^2$ prior already mentioned in the Introduction, and 2. sometimes a missing derivative when translating the parallax distribution function to a distance distribution) that result in biased astrometric distances for lower signal-to-noise parallaxes. \citet{Weiler2025} also provided an exact solution to the problem for the case of a non-informative prior (i.e., only requiring that $d>0$).

\citet{Weiler2025} derived the posterior quantiles for the true distance, given a measured parallax and associated uncertainty using a constant space density prior (his equations 33-35). The resulting distance distribution is broader than earlier estimates but better centered on the true distance, providing reliable estimates down to a signal-to-noise ratio of $\sim 2$. Below this ratio (i.e. beyond $d\simeq3$ kpc for the bulk of stars with $G<18.5$ in {\it Gaia} DR3), distance estimates become increasingly biased and require a careful statistical treatment.

\begin{figure*}
    \centering
    \includegraphics[width=\textwidth]{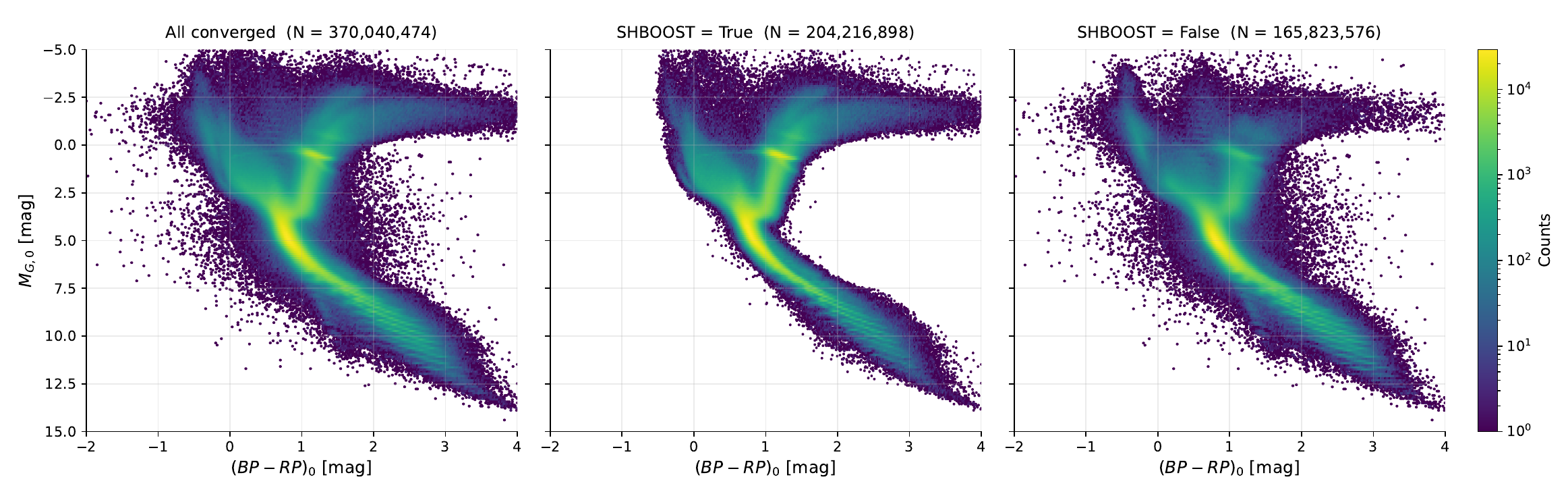}
    \caption{SH26 distance- and extinction-corrected colour--magnitude diagrams, $(BP-RP)_0$ versus $M_{G,0}$. Left: all 370M converged stars with DR3 BP/RP photometry. Middle: the 204M stars with XP-derived input atmospheric parameters. Right: the 165M stars without them.}
    \label{fig:cmd_all}
\end{figure*}

Following the reasoning in \citet{Weiler2025}, we updated our default treatment of distances in the {\tt StarHorse} code. 
For each stellar model, we now sample a set of possible true distances from a truncated Gaussian in parallax (instead of 0, we truncate at 0.0002 mas for all reasonable {\it Gaia} stars), and a set of possible extinction values from a broad Gaussian in extinction (truncated at $-$0.2 mag and $+$10 mag). We then calculate the likelihood in all available observables. In the prior, we exclude the incorrect ``volume element'' (the $\propto d^2$ term of \citealt{Lutz1973}).

\vspace*{-0.4cm}
\subsection{Updated extinction priors}
\vspace*{-0.3cm}

For stars with XP-derived parameters from \citet{Khalatyan2024}, we use their derived $A_V$ extinction (together with twice the respective uncertainty) as a prior for this {\tt StarHorse} run, resulting in broad but informative priors for about half of the input stars.

For stars without XP spectra, we update our prior with respect to \citet{Anders2022} only in the central parts of the Southern Galactic plane 
($239\deg < l < 6\deg$ and $|b| < 10\deg$), for which \citet{Zucker2025} published a new 3D extinction map. 
These authors used the second data release of the five-band optical and near-infrared Dark Energy Camera Plane Survey (DECaPS; \citealt{Saydjari2023}), combined with photometry from VISTA Variables in the Via Lactea \citep{Minniti2010}, 2MASS \citep{Skrutskie2006}, and WISE, as well as {\it Gaia} DR3 to construct a high-angular-resolution 3D dust map that reaches up to $A_V\sim12$ mag, ideal for improving our priors for the inner Galactic disc.
Using the {\tt python} package {\tt dustmaps}, we combined this map with our existing 3D extinction prior (mainly based on the {\tt Bayestar19} 3D dust map; \citealt{Green2019}). 

\vspace*{-0.4cm}
\subsection{New input data based on DR3 XP spectra}
\vspace*{-0.3cm}

The SH26 run uses \textit{Gaia} DR3 \citep{GaiaCollaboration2023} $G$, $G_{\rm BP}$, $G_{\rm RP}$ photometry and parallaxes for all sources with $G<18.5$\,mag. The zeropoint of the DR3 parallaxes was calibrated following \citet{Lindegren2021} and parallax uncertainties were recalibrated following \citet{El-Badry2025}.

For about half of the sources in this input sample, {\it Gaia} DR3 XP spectra are also available. For these sources, we additionally use the stellar parameters ($T_{\rm eff}$, $\log g$, [M/H]) estimates reported in the {\tt SHBoost} catalogue by \citet{Khalatyan2024}. That catalogue was created using gradient-boosted decision trees ({\tt XGBoost}; \citealt{Chen2016}) trained on $\sim8$ million stars with high-quality parameters from spectroscopic surveys, resulting in effective temperature, surface gravity, metallicity, mass, and extinction estimates for 217 million {\it Gaia} sources. At $G\simeq 16$, median uncertainties are 0.01 dex in log $T_{\rm eff}$, 0.20 dex in log $g$, and 0.18 dex in [M/H].

\vspace*{-0.4cm}
\subsection{Catalogue construction and convergence, input and output flags}
\vspace*{-0.3cm}

The pipeline was executed on the full DR3 sample of 402M sources. The final release contains 375M sources with a valid \texttt{StarHorse} posterior ($\mathrm{MISSING}==\mathrm{False}$) and 46 published columns, of which 204M used XP-derived {\tt SHBoost} input parameters ($T_{\rm eff}$, $\log g$, [M/H]) and 171M did not. Table~\ref{tab:sample} summarises the released data. 
The catalogue was processed on the Compute4PUNCH HPC infrastructure of the PUNCH4NFDI consortium using column-pruned parquet reads and task-parallel rendering; all figures in this work were produced reproducibly from the final joined catalogue without any additional {\tt ruwe} or output quality cuts. 

The flag {\tt SHBOOST} encodes the availability of XP-derived {\tt SHBoost} input parameters; it allows us to quantify induced systematics by comparing the subpopulations with ({\tt SHBOOST}={\tt True}) and without ({\tt SHBOOST}={\tt False}). 
The 4 digits of the flag {\tt sh26\_out\_new} are similar to but stricter than in \citet{Anders2022}. The cleanest selection ({\tt sh26\_out\_new}$=${\tt 0000}) gives 336M stars (90\% of the converged data).

\begin{figure*}[htbp]
\centering
\includegraphics[width=.8\textwidth, trim={0 12cm 0 0},clip]{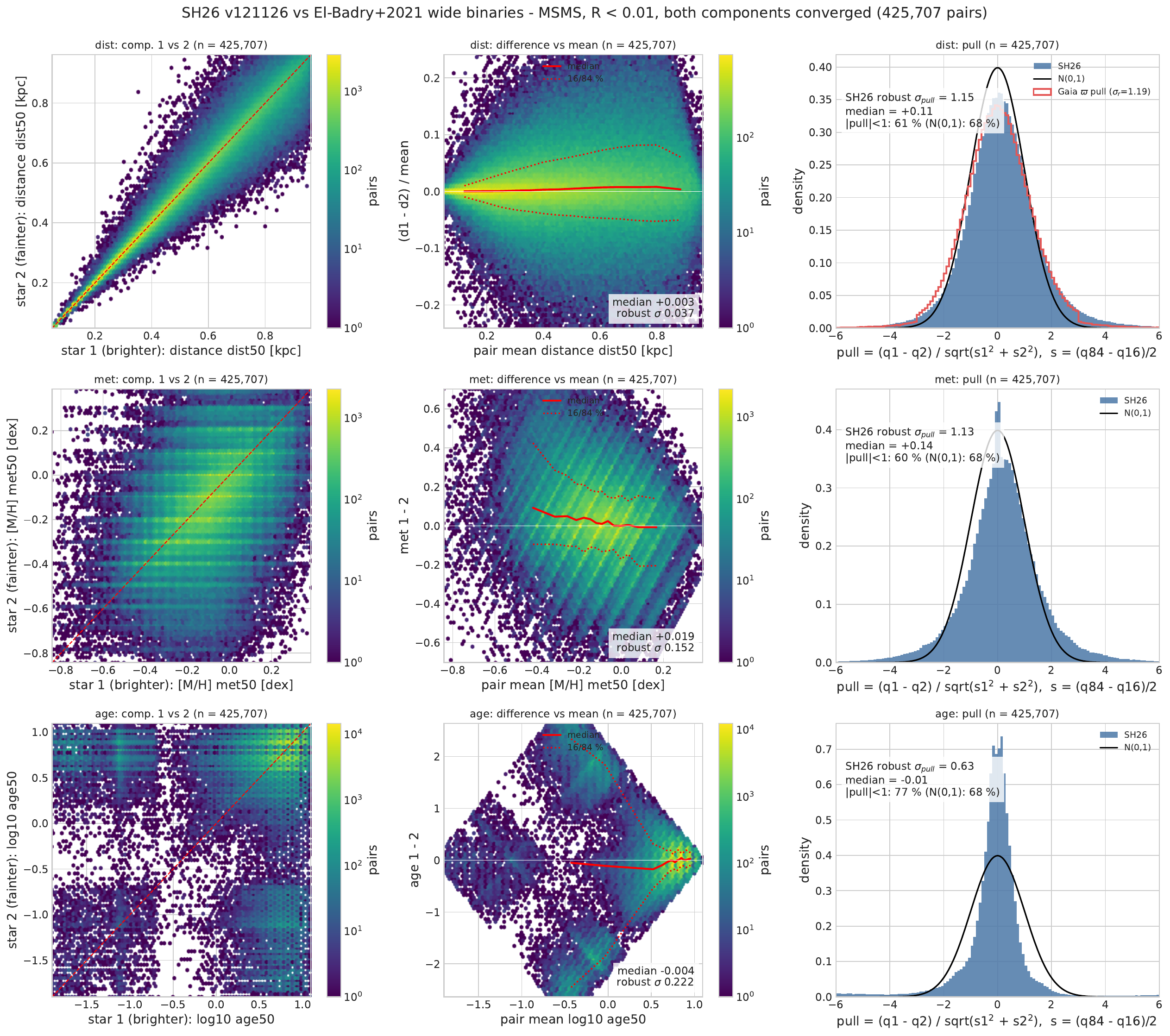}
\caption{SH26 parameters of the two components of MS--MS high-confidence ($R<0.01$) wide binary pairs from \citet{El-Badry2021} (425k pairs with both components converged).
Top row: distance, bottom: [M/H]. Left: component 1 (brighter) versus component 2 (fainter). Middle: difference versus pair mean, with the median and the 16th/84th percentiles.
Right: normalized relative differences compared to a
unit normal distribution.}
\label{fig:el-badry}
\end{figure*}

\vspace*{-0.4cm}
\section{Validation}
\label{sec:validation}
\vspace*{-0.2cm}

In this section, we validate our results using high-quality (and independent, if possible) data for smaller subsets. In particular, we use results obtained from open clusters, asteroseismology, high-quality {\it Gaia} DR3 wide binaries, and spectroscopic surveys to test the reported precision of our parameters.

\textit{Validation with wide binaries:} Since the vast majority of binary stars are born together, resolved binaries can be used to test the accuracy and precision of stellar parameters. 
Using {\it Gaia} EDR3 \citep{GaiaCollaboration2021}, \citet{El-Badry2021} produced a catalogue of resolved binary stars within about 1 kpc from the Sun. They also estimate chance-alignment probabilities for each pair, finding that 1.1 million candidate binaries have chance alignment probabilities below 1\%. Here we use this dataset to test the consistency of our {\tt SH26} parameters, in particular distances and metallicities.

Figure \ref{fig:el-badry} shows the result of this test: we compare the parameters of the fainter star of each pair against the brighter one. While the distances are mostly precise and well-behaved within 1 kpc, as expected when {\it Gaia} DR3 parallaxes are used, we do see a slight trend in the metallicity comparison, hinting at significantly lower accuracy for the metallicities of fainter stars (in particular when no {\it Gaia} XP spectra are available).

\begin{figure}[htbp]
\centering
\includegraphics[width=0.95\linewidth, trim={13cm 12.5cm 0 1cm},clip]{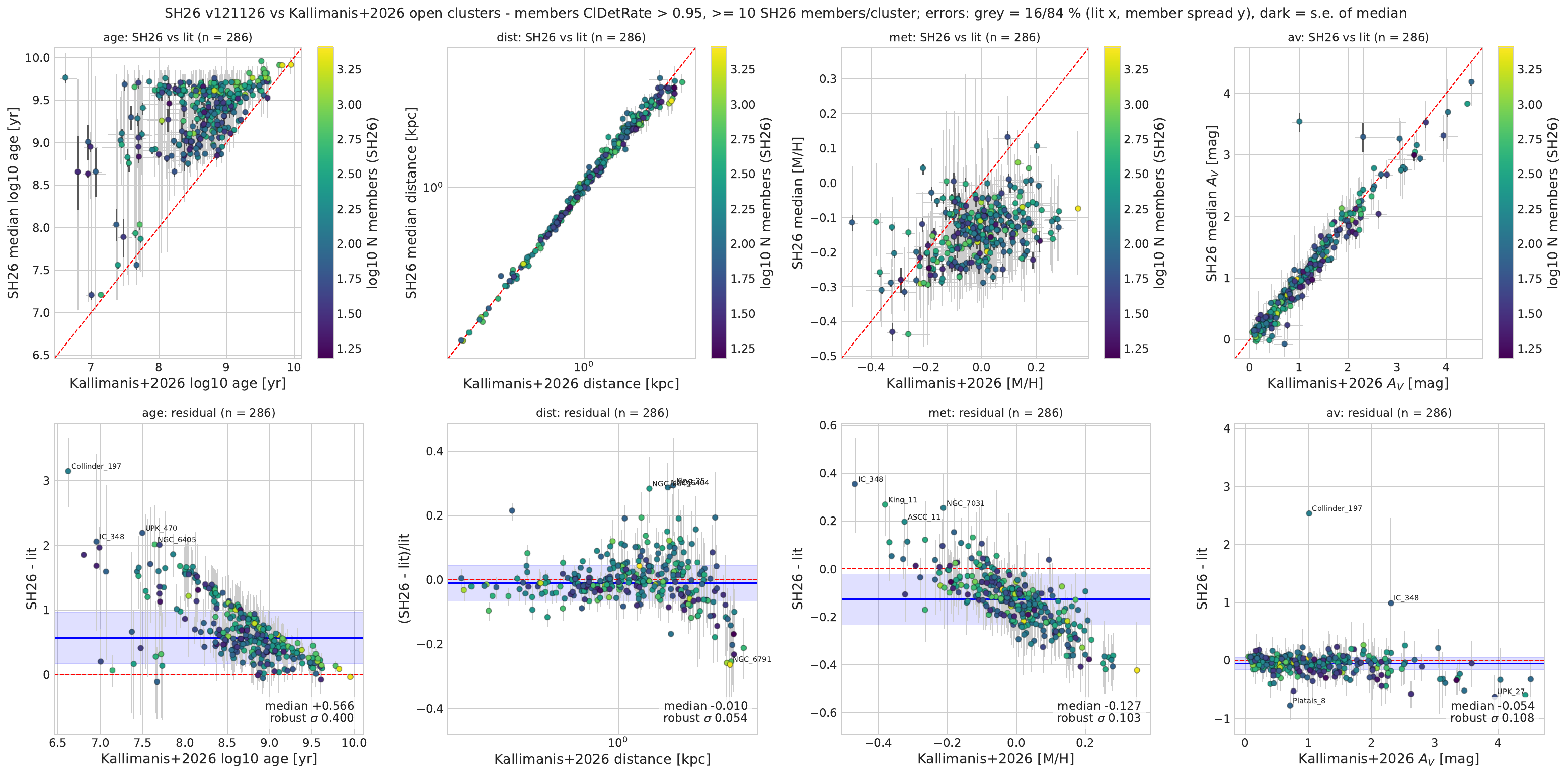}
\caption{{\tt SH26} comparison to the open-cluster parameters (distance, [M/H], and $A_V$) of \citet{Kallimanis2026} for their 286 reference
clusters.}
\label{fig:kallimanis}
\end{figure}

\textit{Validation with open clusters:} Open clusters are fundamental calibrators of stellar evolutionary models and particularly useful to uncover stellar-parameter trends with magnitude, colour, and evolutionary state \citep[e.g.][]{Khalatyan2024}. We therefore compare our results to the recent homogeneous catalogue of {\it Gaia} DR3-based fundamental parameters for open clusters published by \citet{Kallimanis2026}. These authors homogenised metallicity measurements from multiple ground-based spectroscopic surveys and determined precise fundamental cluster parameters (age, distance, extinction) of 320 clusters using a multi-band Bayesian isochrone-fitting approach incorporating also {\it Gaia} DR3 XP spectra. 

For 286 well-fit reference clusters (73,578 member stars; 120,958 of 136,190 {\tt source\_id}s matched in {\tt SH26}), we determine the median {\tt SH26}-minus-cluster offsets as $-1.0\%$ in distance, $-0.127$ dex in [M/H], and $-0.054$ mag in $A_V$ (see Fig.~\ref{fig:kallimanis}). 

\begin{figure}[htbp]
\centering
\includegraphics[width=\textwidth]{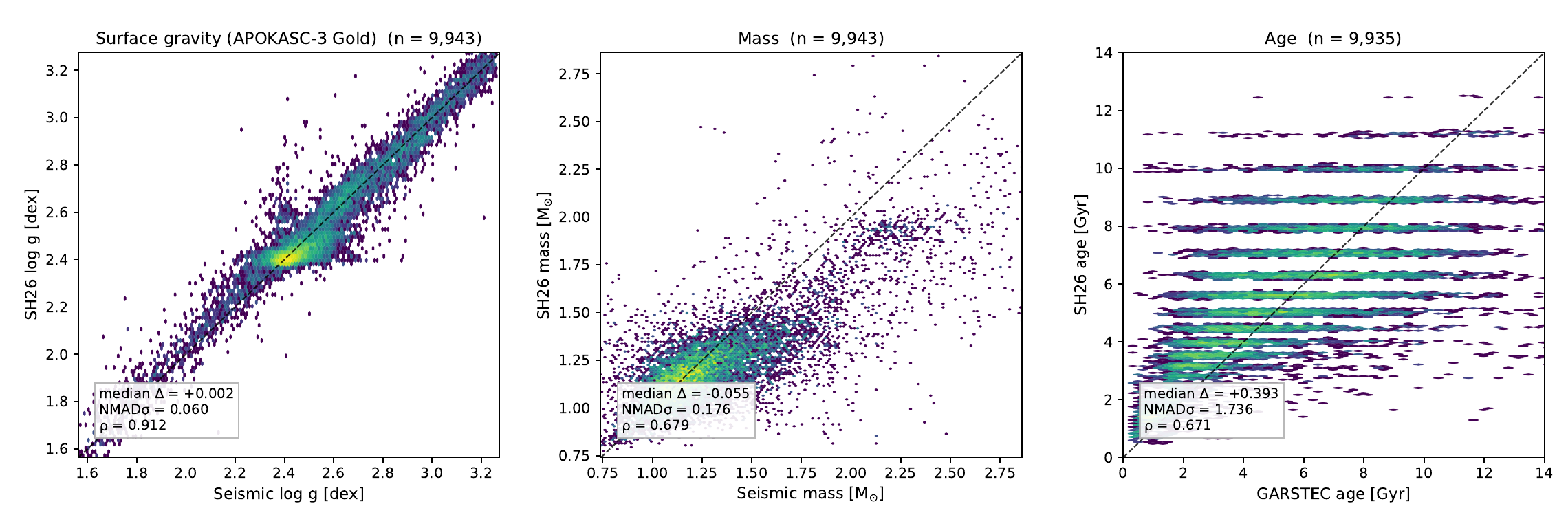}
\caption{Direct comparison of surface gravities, masses, and ages of the 9{,}943 APOKASC-3 gold-sample stars \citep{Pinsonneault2025} with converged {\tt SH26} solutions. The age panel uses the GARSTEC ages published for RGB and RC stars.}
\label{fig:apokasc}
\end{figure}

\textit{Comparison to APOKASC-3:} To validate our results with asteroseismic data, we compare our results to the third version of the APOGEE-{\it Kepler} Asteroseismic Science Consortium catalogue (APOKASC-3; \citealt{Pinsonneault2025}). That catalogue contains evolutionary states, asteroseismic surface gravities, masses, radii, and ages for more than 15,000 evolved (mostly giant-branch) stars with APOGEE DR17 spectroscopy \citep{Abdurro'uf2022}, {\it Kepler} asteroseismology, and {\it Gaia}-derived luminosities.

Crossmatching with {\tt SH26}, we obtain 9,943 APOKASC-3 {\tt Gold}-sample stars (all of them have {\tt SHBoost=True} input parameters). Particularly interesting for this comparisons are the seismically derived surface gravities and masses (see Fig. \ref{fig:apokasc}). For the surface gravities, we find excellent agreement between the two scales, with a median difference of $+0.002$ dex and a normalised median absolute deviation (NMAD) of 0.060.
For the masses, we do see systematic differences: while the median fractional mass offset is moderate ($-4.4\%$), there are significant and opposite-signed offsets for red-giant branch (RGB) and red-clump (RC) stars, and significantly lower masses for secondary RC stars (with masses around 2 $M_{\odot}$). This is in part expected due to the significant difficulty in separating low-mass and secondary RC field stars from spectrophotometry alone. 

Finally, for the 9,935 {\tt Gold} stars with a published GARSTEC age, we compare those ages with the posterior ages from {\tt SH26}. While we recover a correlation ($\rho=0.67$) and a small median offset ($+0.4$ Gyr; see right panel of Fig. \ref{fig:apokasc}), the scatter is expectedly not competitive (NMAD of 1.7) and show signs of a regression-to-the-mean structure; we therefore do not publish ages for this {\tt SH26} run.

\begin{figure}[htbp]
\centering
\includegraphics[width=\textwidth]{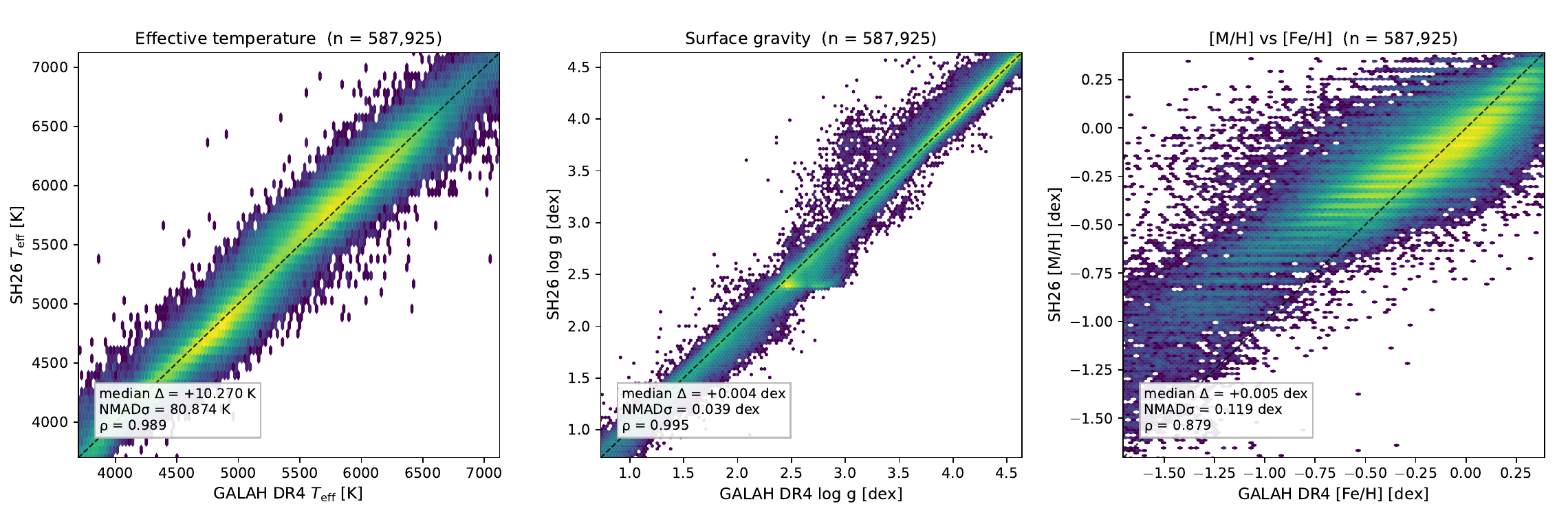}
\caption{Direct comparison of effective temperature, surface gravity and metallicity with GALAH DR4 \citep{Buder2025} for 587{,}925 stars with {\tt flag\_sp}$\,$==$\,$0, $S/N_{\rm CCD3}>30$, and {\tt SHBoost=True} in {\tt SH26}. The vertical axis of the right panel is {\tt SH26} [M/H], which is not exactly the same quantity as GALAH [Fe/H].}
\label{fig:galah}
\end{figure}

\textit{Comparison to GALAH DR4:} Finally, we compare our astrophysical parameter estimates to the GALAH DR4 spectroscopic catalogue \citep{Buder2025}. For the 587,925 stars included in GALAH DR4 (with {\tt flag\_sp == 0} and $S/N_{\rm CCD3} > 30$) and SH26 (with {\tt SHBoost=True}), the SH26 posteriors agree with GALAH DR4 with median offsets of $+10.3$ K in $T_{\rm eff}$, $+0.004$ dex in $\log g$ and $+0.005$ dex in metallicity (NMAD 81 K, 0.039 dex and 0.119 dex, respectively). Relative to the {\tt SHBoost} input estimates, the posteriors move by $-2.2$ K in $T_{\rm eff}$, $+0.009$ dex in $\log g$ and $-0.010$ dex in [M/H]: the temperature shift is small, gravity agreement improves against the GALAH DR4 scale, and the abundance comparison should not be over-interpreted (we compare posterior [M/H] estimates to [Fe/H], which are not the same quantity). Since both SH26 and GALAH parameters share {\it Gaia} DR3 astrometry and photometry input, and both employ PARSEC stellar-model grids, this comparison should be regarded as a conditional consistency check rather than independent accuracy validation.

\vspace*{-0.4cm}
\section{Results}
\label{sec:results}
\vspace*{-0.2cm}

\begin{table}[t]
\centering
\caption{Statistics of the {\tt SH26} run published via \url{data.aip.de} and \url{gaia.aip.de}.}
\label{tab:sample}
\small
\begin{tabular}{lrr}
\hline
Selection & $N$ & Fraction \\
\hline
{\it Gaia} DR3 input sample ($G<18.5$)        & 402{,}121{,}784 & \\
Converged ($\mathrm{MISSING}{=}\mathrm{False}$) & 375{,}328{,}032 & 93.3\% \\
\quad of which {\tt SHBOOST}$=${\tt True} & 204{,}239{,}475 & 50.8\% \\
\quad of which {\tt SHBOOST}$=${\tt False} & 171{,}088{,}557 & 42.5\% \\
Clean quality flags ({\tt sh26\_out\_new}$=${\tt 0000}) & 336{,}482{,}914 & 83.7\% \\
\hline
\end{tabular}
\end{table}

The statistics of the {\tt SH26} dataset are summarised in Table~\ref{tab:sample}. As usual, we publish the marginal posterior statistics as the 5th, 16th, 50th, 84th and 95th percentiles for distance and $A_V$, and as the 16th, 50th and 84th percentiles for $T_{\rm eff}$, $\log g$, [M/H], and mass.




Figure~\ref{fig:cmd_all} shows the dereddened colour--magnitude diagram (CMD) for the 375M converged sources in the {\tt SH26} release. The figure also compares the CMD of the full sample with the subpopulations for which {\tt SHBoost} spectral labels \citep{Khalatyan2024} were available ({\tt SHBoost}={\tt True}) and absent ({\tt SHBoost=False}), illustrating how much cleaner the CMD appears when XP data are available. This is partly due to a simple magnitude effect (stars without DR3 XP spectra have typically $G>17.65$ and therefore less precise parallaxes), but mostly due to the additional information derived from the XP data.

\begin{figure*}[htbp]
\centering
\includegraphics[width=\textwidth]{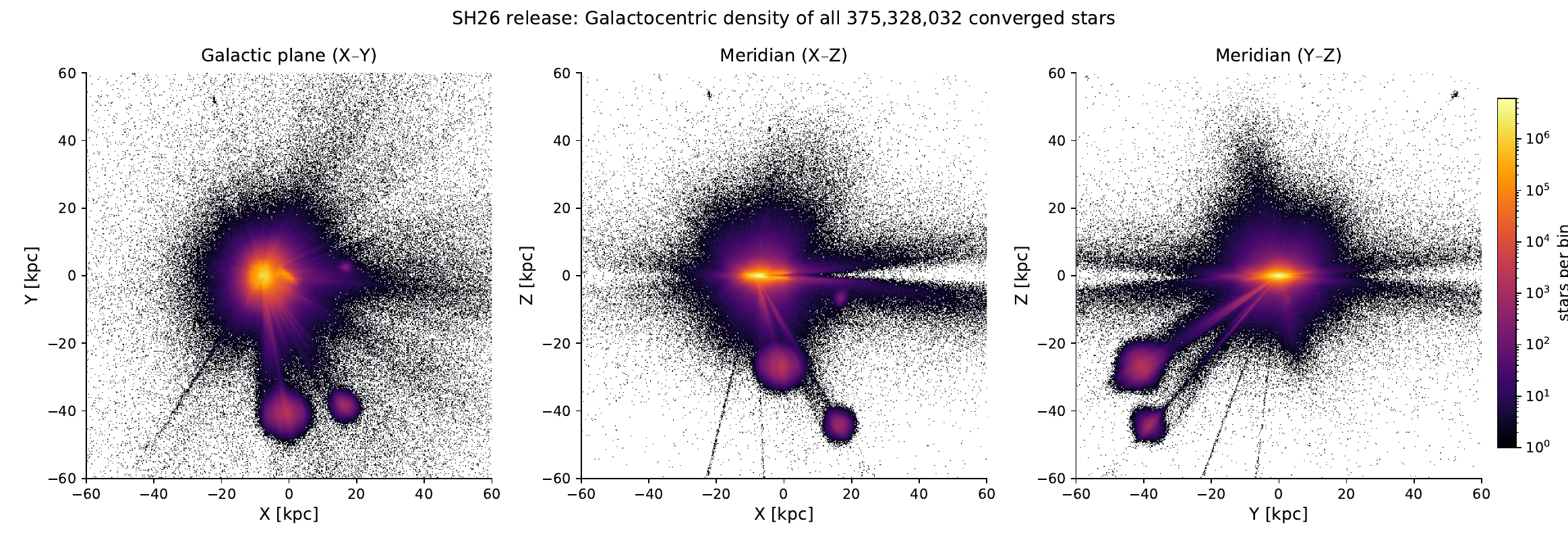}
\caption{Stellar density of all 375M converged stars in {\tt SH26}, in Galactocentric $X$--$Y$, $X$--$Z$, and $Y$--$Z$ coordinates. The logarithmic colour scale is shared by the three
panels.}
\label{fig:xyz_all}
\end{figure*}




\begin{figure*}
\includegraphics[width=\textwidth]{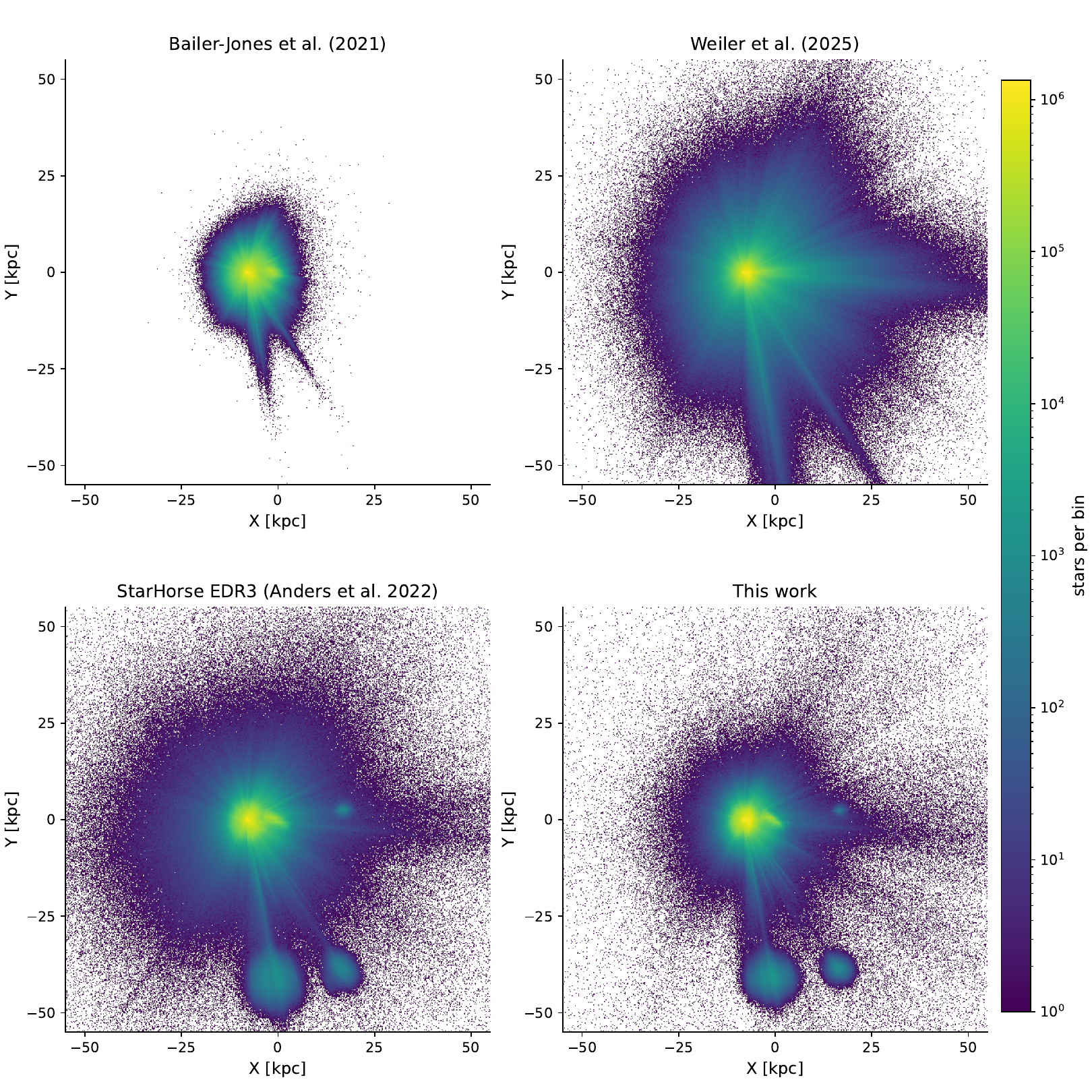}
\caption{Galactocentric $X$--$Y$ stellar density obtained from four distance prescriptions, all on the same selection ($|Z|<50$\,kpc) and shown on a single shared logarithmic colour scale. Top left: geometric parallax distances of \citet{Bailer-Jones2021}. Top right: uninformative-prior Bayesian distances of \citet{Weiler2025}. Bottom left: our previous {\tt StarHorse} EDR3 distances \citep{Anders2022}. Bottom right: the new DR3 distances of this release. The four maps differ little in their central concentration but strongly in the extent of the diffuse outer field: the geometric distances confine most of the density to a compact region around the Galactic centre, whereas the \citet{Weiler2025} inversion and both {\tt StarHorse} runs populate the outer disc much more broadly.}
\label{fig:xy_largemaps}
\end{figure*}

Figure~\ref{fig:xyz_all} shows the spatial distribution of the full converged sample in Galactocentric Cartesian coordinates, highlighting the extent of the {\it Gaia} DR3 data.
However, both statistical and systematic distance uncertainties can distort our view of Galactic and large-scale structure (e.g. \citealt{Schonrich2012, Anders2019}). We recall that the parallax distance scale ultimately also determines our calibration of Cepheid distances and, thus, the cosmic distance ladder and the Hubble constant. It is therefore interesting to investigate even relatively small distance biases. In Fig. \ref{fig:xy_largemaps} we show an example of the effect of using our newly computed distances versus the geometric distances computed by \citet{Bailer-Jones2021} and our earlier distance estimates \citep{Anders2022}, both also based on {\it Gaia} DR3 parallaxes, as well as against the uninformative-prior distances computed following \citet{Weiler2025}. 
The four prescriptions differ little in their central concentration but strongly in the extent of the diffuse outer field: the geometric \citet{Bailer-Jones2021} distances confine most of the density to a compact central region, whereas the  \citet{Weiler2025} inversion and
both {\tt StarHorse} runs populate the outer box much more broadly.

\begin{figure}[htpb]
\centering
\includegraphics[width=\textwidth]{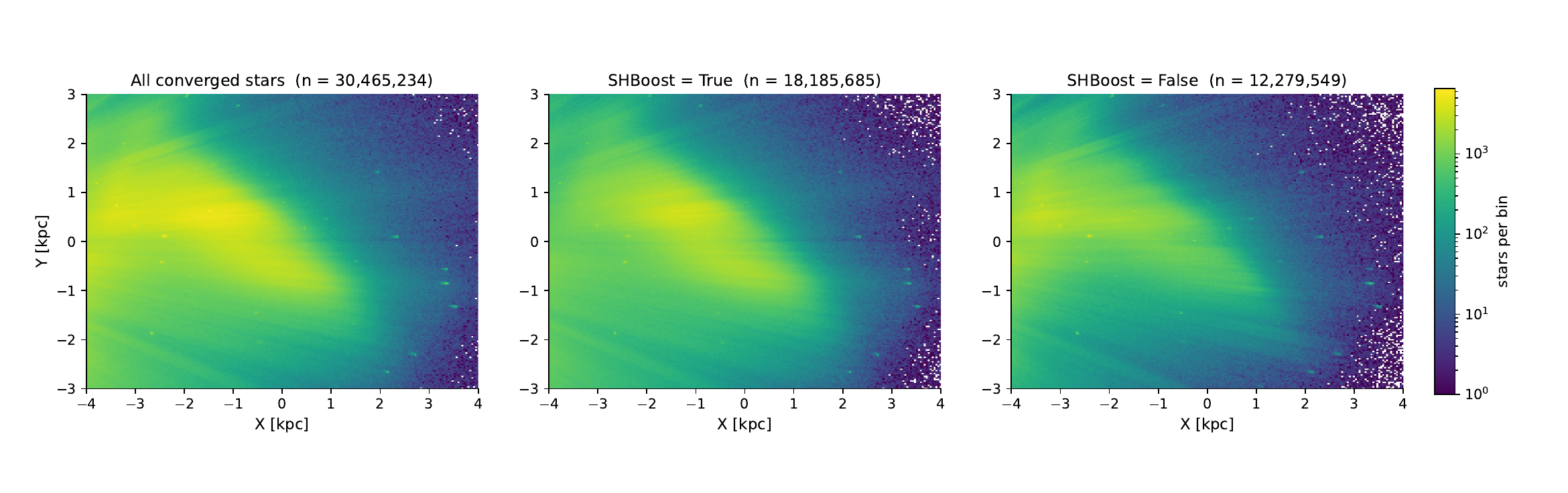}
\caption{Stellar density in the central Milky Way: all converged stars (left), and split by whether XP-derived input parameters were available (middle and right).}
\label{fig:shboost_xy_zoom}
\end{figure}

One of the prime targets of the {\tt SH26} run was the central bulge and bar of the Milky Way (see Fig. \ref{fig:shboost_xy_zoom}). This region combines high extinction, extreme source crowding, and strong distance degeneracies --- which are the conditions under which we expect the \citet{Weiler2025} correction, the improved extinction prior in the inner disc, and {\tt SHBoost} inputs to render the largest improvement over our previous results. Our results in this region (middle panel of Fig. \ref{fig:shboost_xy_zoom}) have already served as an improved input catalogue for 4MOST Science Performance Verification experiment targeting the deep Galactic bulge (Queiroz et al., in prep.).

\vspace*{-0.4cm}
\section{Conclusions and future work}\label{sec:conclusions}
\vspace*{-0.2cm}

We have presented a new \texttt{StarHorse} run on \textit{Gaia} DR3 that delivers homogeneous stellar parameters, distances, and extinctions for $G<18.5$\,mag. Three changes with respect to
our previous release drive the improvement: the corrected treatment of parallaxes following \citet{Weiler2025}, a new 3D extinction prior in the Southern inner Galactic plane based on
\citet{Zucker2025}, and the use of XP-spectra-derived atmospheric parameters \citep{Khalatyan2024} for the roughly half
of the sample. 
Starting from 402M input sources, {\tt StarHorse} converged for 375M stars (204M of them with XP-derived input data).

We validated the catalogue against four external data sets. For the 286 open clusters studied by \citet{Kallimanis2026}, we find median offsets of $-1.0\%$ in distance, $-0.127$\,dex in
[M/H], and $-0.054$\,mag in $A_V$. Compared to the APOKASC-3 catalogue \citep{Pinsonneault2025}, our surface
gravities agree to $+0.002$\,dex with a MAD of 0.060\,dex, while the derived masses show opposite-signed offsets for RGB and RC stars, where their gravity regimes overlap. Comparing to GALAH DR4 \citep{Buder2025}, we find offsets of $+10$ K in $T_{\rm eff}$, $+0.004$ dex in $\log g$, and
$+0.005$ dex in [Fe/H], although this excellent agreement is mostly inherited from the XP-derived stellar parameter input values.

The main scientific gain of the {\tt SH26} is that our distances now show less systematics that distort the large-scale structure of the Milky Way, and the combination of the new extinction prior and the XP-based atmospheric parameters sharpens our view of the bulge and bar region, where high extinction and crowding previously limited both accuracy and precision. We release the catalogue as {\tt parquet} files in 12{,}288 HEALPix level-5
tiles and in the adaptive {\it Gaia} DR4-style partition via
\url{https://data.aip.de}, and via ADQL queries at \url{https://gaia.aip.de}. Instructions for accessing the full posterior approximations can be found at \url{https://github.com/arm2arm/starhorse_db}.

The roadmap for future {\tt StarHorse} runs is set by \textit{Gaia} DR4 \citep{GaiaCollaboration2026}. We expect serious improvements for an upcoming dedicated {\it Gaia} DR4 {\tt StarHorse} run including RVS data, as well as for the near-future SDSS and 4MOST data releases.

%
%
\small  
%
\vspace*{-0.4cm}
\section*{Acknowledgments}   
%
We gratefully acknowledge the computing time provided on the Compute4PUNCH infrastructure of the \href{https://www.punch4nfdi.de/}{PUNCH4NFDI} consortium, funded by the Deutsche Forschungsgemeinschaft (DFG, German Research Foundation) – project number 460248186 (PUNCH4NFDI). A substantial part of the {\tt StarHorse} calculations was carried out on more than 2000 cores over several weeks. 
This work was partially funded by the Spanish MICIN/AEI/10.13039/501100011033 and the European Union through grants PID2021-122842OB-C21 and RYC2021-031638-I, and the Institute of Cosmos Sciences University of Barcelona (ICCUB, Unidad de Excelencia ’Mar\'{\i}a de Maeztu’) through grant CEX2019-000918-M. 
This work has made use of data from the European Space Agency (ESA) mission {\it Gaia} (\url{http://www.cosmos.esa.int/gaia}), processed by the {\it Gaia} Data Processing and Analysis Consortium (DPAC, \url{http://www.cosmos.esa.int/web/gaia/dpac/consortium}). Funding for the DPAC has been provided by national institutions, in particular the institutions participating in the {\it Gaia} Multilateral Agreement.

\vspace{-.5cm}
\newpage
\setlength{\bibsep}{0pt}
\begin{singlespace}
{\small
\bibliographystyle{aa}
\bibliography{biblio}
}
\end{singlespace}
%
%
%
%
\end{document}